\documentclass{article}

\usepackage[utf8]{inputenc}
\usepackage[margin=30mm]{geometry}
\usepackage{parskip}
\usepackage{hyperref}
\usepackage{url}
\usepackage[pdftex]{graphicx}
\usepackage{textgreek}
\usepackage{longtable}
\usepackage{booktabs}
\usepackage[square,numbers,compress]{natbib}
\usepackage{amsmath}
\usepackage{mathtools}
\usepackage{makecell}
\usepackage{arydshln}
\usepackage{pifont}
\usepackage{xcolor}
\usepackage{tabularray}
\usepackage{multirow}
\usepackage[frozencache]{minted}
\usepackage{authblk}
\usepackage{lipsum}
\usepackage{float}

\usepackage[labelsep=space]{caption}
\definecolor{LightGray}{gray}{0.9}

\title{\textbf{Molly.jl: flexible, fast and differentiable molecular simulation}}

\author[1,*]{Joe G Greener\rule[20pt]{0pt}{0pt}} 
\author[1]{Alexandre Blanco-González}
\author[2]{Ethan J Meitz}
\author[1]{Richard Y Geng}
\author[1]{Evianne Rovers}
\author[1]{Giuseppe Gambini}
\author[1]{Thea K Schulze}
\author[1]{Matthew J Gummow}
\author[1]{Minhong Guo}
\author[3]{Jaydev Singh Rao}
\author[4]{Pranay Venkatesh}
\author[5]{Siva Sathyaseelan D N}
\author[6,7]{Sebastian Micluța-Câmpeanu}
\author[8]{Teemu Järvinen}
\author[9]{Noé Blassel}
\author[10]{Nathan Zimmerberg}
\author[11]{Immanuel Sulzer}
\author[12]{Yannick Witzky}
\author[13,14]{Davide Crucitti}
\author[15]{Diego Ugarte La Torre}
\author[16]{Leandro Martínez}
\author[17]{James Schloss}
\author[6]{Tim Besard}
\author[18]{William S Moses}
\author[19]{Valentin Churavy}

\affil[1]{Medical Research Council Laboratory of Molecular Biology, Cambridge CB2 0QH, United Kingdom}
\affil[2]{Department of Mechanical Engineering, Carnegie Mellon University, Pittsburgh, Pennsylvania 15213, USA}
\affil[3]{Institute for Theoretical Physics, KU Leuven, Celestijnenlaan 200D, 3001 Leuven, Belgium}
\affil[4]{Department of Chemistry, University of Colorado Boulder, Boulder, Colorado 80309, USA}
\affil[5]{Department of Chemistry, Indian Institute of Technology (BHU), Varanasi, India}
\affil[6]{JuliaHub Inc.}
\affil[7]{University of Bucharest, Romania}
\affil[8]{Department of Mathematics, University of British Columbia, 1984 Mathematics Road, Vancouver, British Columbia V6T 1Z2, Canada}
\affil[9]{Institute of Mathematics, EPFL, Lausanne Switzerland}
\affil[10]{Biophysics Program, University of Maryland, College Park, MD, USA}
\affil[11]{Heidelberg University, Institute for Theoretical Physics, Philosophenweg 16, 69120 Heidelberg, Germany}
\affil[12]{Institute of Physics, Johannes Gutenberg University Mainz, Staudingerweg 7-9, 55128 Mainz, Germany}
\affil[13]{Department of Pharmacy, University of Santiago de Compostela, Santiago de Compostela}
\affil[14]{Group of Computational Hematology and Genomics, Health Research Institute of Santiago, Santiago de Compostela}
\affil[15]{Department of Physics, Graduate School of Science, The University of Tokyo, Japan}
\affil[16]{Institute of Chemistry and Center for Computing in Engineering and Sciences, Universidade Estadual de Campinas (UNICAMP), 13083-861 Campinas, São Paulo, Brazil}
\affil[17]{Computer Science and AI Laboratory, Massachusetts Institute of Technology, Boston, MA, USA}
\affil[18]{University of Illinois Urbana Champaign, USA}
\affil[19]{Center for Scientific High Performance Computing, Saarland University, Germany}
\affil[*]{Corresponding author: jgreener@mrclmb.ac.uk}

\date{}

\begin{document}

\maketitle


\begin{abstract}
\normalsize
\noindent Molecular dynamics (MD) is a computational technique to explore the movement and interaction of atoms, from noble gases to biological macromolecules. Molly.jl is a pure Julia package for MD. It implements many features used for MD simulations, particularly those of biomolecules, and shows performance competitive with mature alternatives across a variety of backends. What sets it apart is its flexibility, with users able to combine components and define performant new ones in a high-level language. It is differentiable, meaning that it can be used to train force fields by taking gradients through various functions. It is well-suited for both methods development and production runs and is available under a permissive licence.
\end{abstract}

\clearpage

\section*{Introduction}
Molecular dynamics (MD) is a computational technique used to explore the movement and interaction of atoms and molecules \cite{Hollingsworth2018, LindorffLarsen2011}.
Many mature, open source packages for MD exist including GROMACS \cite{Abraham2015}, LAMMPS \cite{Thompson2022}, OpenMM \cite{Eastman2024, Eastman2017} and AMBER \cite{Case2025}.
These packages have to balance flexibility with performance, and in general provide heavily optimised standard algorithms rather than exposing all aspects of simulation to the user.
Consequently, there are use cases they do not fully serve: user-defined potentials, custom integrators, and non-standard enhanced sampling or free energy methods.
There are exceptions such as custom interactions in OpenMM \cite{Eastman2012, Eastman2017}.

None of the mature packages are compatible with automatic differentiation (AD), where gradients are taken through code \cite{Baydin2018, Rackauckas2020}.
AD has become increasingly useful for training force fields by differentiating potential energies \cite{Thaler2021}, integrating force fields into neural networks  \cite{BlancoGonzalez2026} or taking gradients through simulations \cite{Greener2024, Han2025}.
Recent packages such as TorchMD \cite{Doerr2021}, Jax MD \cite{Schoenholz2019}, DMFF \cite{Wang2023}, TorchFF \cite{Wang2026} and $\partial$-HyMD \cite{Orlandi2026} do support these features, but often lack the high performance and support for biomolecules of mature packages.

Julia is a high-level programming language that uses just-in-time compilation to achieve performance comparable to languages like C \cite{Bezanson2017}.
It is widely-used for scientific programming \cite{Roesch2023} and has a supportive community.
Julia packages such as CUDA.jl \cite{Besard2019, Besard2019b} and KernelAbstractions.jl \cite{ChuravyKA} provide high-level interfaces to different backend architectures, allowing high performance on most GPUs.
Molly.jl is a package for MD written purely in Julia.
Unlike most packages that have a high-level user interface but use low-level languages under the hood, Molly uses the same language from user scripts to low-level kernels.
It installs in one command using the Julia package manager.
It has been in development since 2018, has had over 40 contributors, and we now believe it has reached a point where it is of use to both MD developers and users.
The recent 1.0 version tag indicates stability of the interface.
It is especially useful for defining custom interactions and integrators, running small to medium systems with high performance, flexible virial calculation and using modern free energy methods.

Molly has already been used to train an implicit solvent force field for disordered proteins \cite{Greener2024}, carry out reversible simulation to train force fields \cite{ Greener2025}, train a molecular mechanics force field from scratch \cite{BlancoGonzalez2026}, compute transport coefficients \cite{Blassel2024, Spacek2025, Wu2025}, study ring polymers \cite{Ayoubi2026}, and develop integrators for coarse-grained systems \cite{Yamada2025}.
It joins a wider ecosystem of Julia packages related to atomistic modelling including DFTK.jl \cite{Herbst2021}, Fermi.jl \cite{Aroeira2022}, ACEpotentials.jl \cite{Witt2023}, CellListMap.jl \cite{Martinez2022}, BioStructures.jl \cite{Greener2020}, BiochemicalAlgorithms.jl \cite{Leclaire2025} and Packmol.jl \cite{Martinez2009}.

\section*{Methods}

In general, the algorithms used are similar to those in related software like OpenMM \cite{Eastman2024, Eastman2017}, GROMACS \cite{Abraham2015, Pall2020} and OpenFE \cite{Baumann2026}.
Here we give details of specific algorithms used in the package.
Other algorithms are described in the references given in the Features section.

\subsubsection*{Interaction types}

Molly allows force fields to consist of three interaction types:
\begin{itemize}
    \item Pairwise interactions are present between all or most atom pairs, for example the Lennard-Jones potential.
    \item Specific interactions are present between specific atoms, for example the harmonic bond potential.
    \item General interactions are a free-form interaction that can access the whole system and output forces for all atoms. This is useful for neural network potentials and implicit solvent models.
\end{itemize}
Widely-used interactions are available, with documentation for defining new ones of each type.
This separation allows custom interactions to run at the same speed as built-in interactions.

\subsubsection*{CPU pairwise interactions}

The default simulation path on CPU uses the CellListMap.jl package to find neighboring pairs with the cell list algorithm \cite{Martinez2022}.
Neighbors are found every few simulation steps with a skin distance.
Particle displacements are tracked so that neighbor recomputation can be called only when required to avoid missing neighbors.
Julia's multithreading is used to loop over neighboring pairs each step to calculate the pairwise forces or potential energy.

\subsubsection*{GPU pairwise interactions}

Due to the high-level nature of Julia code, much code is shared between CPU and GPU.
For example, there is one implementation of each integrator where broadcasting is used to run on CPU or GPU.
Each interaction like the Lennard-Jones potential or a harmonic bond is only defined once.
The default GPU path uses the tile algorithm from OpenMM \cite{Eastman2010}, which considers pairs of blocks of 32 atoms and does not require a separate neighbor computation step.
Using KernelAbstractions.jl \cite{ChuravyKA} allows this path to run on all supported GPU backends.
There are some differences to the OpenMM implementation, for example using an inner neighbor list like GROMACS \cite{Pall2020}, with further details in the code.
Kernel launch parameters are tuned automatically for performance.

\subsubsection*{Units}

Molly makes use of the Unitful.jl package.
All quantities with physical units have them annotated in the code, with unit compatibility being checked automatically.
This helps prevents silent unit conversion errors.

\subsubsection*{Random number generation}

Pseudo-random numbers are generated efficiently using the Philox algorithm \cite{Salmon2011}.
A random seed can be passed to many functions, including simulation, meaning that simulations can be run with reproducible randomness.

\subsubsection*{Force fields}

Molly comes bundled with popular force fields such as AMBER14, GAFF, CHARMM36, a99SB-disp and various water models.
It is compatible with force fields in the OpenMM XML file format, for example those from OpenMMForceFields \cite{ChoderaOMMFF}.
There are also performant implementations of the ReaxFF force field \cite{vanDuin2001, Chenoweth2008} to carry out reactive simulations and the ANI machine learning interatomic potential (MLIP) \cite{Smith2017}.

\subsubsection*{Automatic differentiation}

Molly is compatible with the Enzyme.jl package for AD \cite{Moses2020, Moses2021}, having switched from the use of Zygote \cite{Innes2018, Revels2018} previously.
Enzyme allows high performance AD, including on multithreaded and GPU code.
On CPU most code is differentiated directly, with a fast reverse mode AD path for the potential energy summation.
On GPU, where Enzyme support is more limited and high performance is harder to obtain with hand-written kernels, reverse mode AD kernels are written for the forces and potential energy summation.
Writing custom Enzyme functions like this gives good performance whilst allowing interactions to work with AD without modification.

\subsubsection*{Free energy methods}

Molly implements several algorithms to obtain free energy profiles, be it along a geometric collective variable (CV) or along an alchemical transformation of the atoms in a system. We support the Multistate Bennett Acceptance Ratio (MBAR) \cite{Shirts2008} to analyse the results of independent simulations run in parallel. This requires setting up and running the simulations beforehand, after which the results can be efficiently post-processed. Molly also supports two efficient adaptive-sampling schemes that provide the same level of information as MBAR, but from a single extended ensemble simulation instead of parallel equilibrium simulations to be post-processed. The supported schemes are the Accelerated Weight Histogram (AWH) method \cite{Lidmar2012, Lindahl2014, Lundborg2021} and Times Square Sampling (TSS) \cite{Predescu2024}. Molly provides a self-contained implementation of both methods, from system setup to free energy calculation, supporting arbitrary CVs. Unique to Molly is the adaptation to TSS of the deconvolution scheme \cite{Lindahl2014}, originally developed for AWH, to obtain unbiased free energy estimates. 

Along with the free energy algorithms, Molly contains a centralised hybrid system setup for absolute and relative binding free energy calculations. There are many options to choose from, including single-topology and dual-topology, different lambda schedulers, a variety of softcore potentials, and options to match GROMACS \cite{Abraham2015} or OpenFE \cite{Baumann2026} settings. Ensemble simulations can be run in parallel on different GPUs on a machine.

\subsubsection*{Virial calculation}

Running simulations at constant pressure is a fundamental capability of any MD engine since many experiments are carried out under such conditions. Many approaches exist to maintain constant pressure in MD, such as the Monte Carlo barostat \cite{Chow1995, Aqvist2004}, but virial-based approaches \cite{Berendsen1984, Bernetti2020} are arguably more flexible since, given the tensorial nature of the virial, they naturally lead to fully anisotropic control of the pressure. Molly calculates the virial during the force calls, which avoids a second loop over the atoms. To further improve performance, the virial is only calculated when explicitly needed for a simulation step. Julia's dispatch allows a single kernel implementation from which the virial calculation is removed when not required. The virial is supported for built-in and custom pairwise and specific interactions, constraints, Ewald summation, virtual sites and bias potentials.

\subsubsection*{Floating point precision}

The floating point precision can be configured.
There are two precisions associated with a simulation: a precision for most operations such as integration and force calculation, and a precision for numerically sensitive operations such as accumulations for the potential energy and virial.
By default, both of these precisions are double (64-bit) on CPU, where the performance changes less with precision.
On GPU, the default is single precision (32-bit) in general and double precision for the sensitive accumulations.
The Metal backend can only run in single precision as double precision is not supported on the device.

\subsubsection*{Software versions}

Throughout the paper we use Molly.jl 1.0.1, KernelAbstractions.jl 0.10.9, CUDA.jl 6.6.0 with CUDA 13.5, AMDGPU.jl 2.13.1, Metal 1.13.0 and Julia 1.13.4.
OpenMM v8.6.1 is used with CUDA 12 and Python 3.14.10.
BenchmarkTools.jl \cite{Chen2016} was used for Julia benchmarks.

\subsubsection*{Test systems}

Two macromolecular systems are used throughout the paper for testing and benchmarking.
The solvated 46-residue crambin protein has 13,191 atoms.
Apolipoprotein A1 (ApoA1) has 92,224 atoms, comprising 392 protein residues, 160 POPC lipids, and 21,458 water molecules.
It is taken from the OpenMM benchmarks \cite{Eastman2024, Eastman2017}.

\section*{Features}

Molly implements many widely-used features for molecular simulation:
\begin{itemize}
    \item Non-bonded interactions - Lennard-Jones van der Waals/repulsion force, electrostatic Coulomb potential and reaction field \cite{Tironi1995}, gravitational potential, soft sphere potential, Mie potential, Buckingham potential, double exponential potential.
    \item Gapsys \cite{Gapsys2012} and Beutler \cite{Beutler1994} soft core variants for alchemical simulation.
    \item Bonded interactions - harmonic and Morse bonds, bond angles, various torsion angles, harmonic position restraints, FENE bonds and CMAP torsions.
    \item Ewald and particle mesh Ewald (PME) electrostatic summation \cite{Darden1993, Essmann1995}.
    \item ReaxFF simulation \cite{vanDuin2001, Chenoweth2008} and charge equilibration methods.
    \item Interfaces to allow the definition of new interactions, simulators, thermostats, loggers and bias potentials.
    \item Read in OpenMM XML force field files and coordinate files supported by Chemfiles.jl. Support for graph-based residue template matching, residue patches and NBFIX terms.
    \item Write out trajectory files in formats supported by Chemfiles.jl, including DCD and XTC.
    \item Verlet, velocity Verlet, Störmer-Verlet, flexible Langevin \cite{Zhang2019, Fass2018}, Nosé-Hoover, multiple time step \cite{Tuckerman1992, Lagardere2019} and dissipative particle dynamics \cite{Groot1997} integrators.
    \item Andersen \cite{Andersen1980}, Berendsen \cite{Berendsen1984} and velocity rescaling \cite{Bussi2007} thermostats.
    \item C-rescale \cite{Bernetti2020}, Monte Carlo \cite{Chow1995, Aqvist2004} and Berendsen \cite{Berendsen1984} barostats with flexible virial calculation.
    \item Steepest descent, FIRE \cite{Bitzek2006} and L-BFGS \cite{Nocedal1980} energy minimization.
    \item Enhanced sampling methods including replica exchange MD, metadynamics, TSS \cite{Predescu2024} and AWH \cite{Lidmar2012}.
    \item Monte Carlo simulation.
    \item Periodic, triclinic and infinite boundary conditions. Run simulations in 2D or 3D.
    \item Constraints with SHAKE \cite{Ryckaert1977}, RATTLE \cite{Andersen1983}, LINCS \cite{Hess1997} and SETTLE \cite{Miyamoto1992}.
    \item Virtual sites defined in various ways.
    \item Flexible loggers to track arbitrary properties throughout simulations, including arbitrary time correlations.
    \item Cutoff and mixing algorithms for non-bonded interactions.
    \item Various neighbor list implementations to speed up the calculation of non-bonded forces. Automatic displacement tracking to keep neighbor lists up to date.
    \item Implicit solvent Generalized Born and Surface Area (GBSA) methods \cite{Onufriev2004, Nguyen2013}.
    \item Set up crystal systems using SimpleCrystals.jl.
    \item Flexible bias potentials and CVs with automated gradient calculation for CVs.
    \item Native support for the ANI MLIP \cite{Smith2017}.
    \item Automatic multithreading on CPU.
    \item GPU acceleration on all backends supported by KernelAbstractions.jl \cite{ChuravyKA}, including NVIDIA, AMD, Intel and Apple GPUs.
    \item Run with single or double floating point precision.
    \item Hydrogen mass repartitioning \cite{Hopkins2015}.
    \item Some analysis functions, e.g. the radial distribution function.
    \item Visualise simulations as animations with Makie.jl \cite{Danisch2021}.
    \item Compatibility with AtomsBase.jl and AtomsCalculators.jl, allowing integration with the wider Julia package ecosystem.
    \item Interface to use Python ASE calculators \cite{Larsen2017}. Molly can be used with i-PI and as an ASE calculator via IPICalculator.jl.
    \item Control of random numbers during simulation, allowing reproducible stochastic simulations.
    \item Differentiable functions, including energies, forces, simulations and the \textlambda\ gradients required for thermodynamic integration. Gradients pass through loggers, analysis functions, PME, implicit solvent, constraints and integrators.
\end{itemize}

Features not implemented include:
\begin{itemize}
    \item System preparation such as adding hydrogens, solvent and ions. Other software like Packmol.jl \cite{Martinez2009} is able to do this.
    \item Some popular enhanced sampling methods \cite{Henin2022}.
    \item Quantum mechanical methods such as density functional theory (DFT) \cite{Herbst2021} and multi-scale modelling.
    \item Domain decomposition to allow scaling across many threads and GPUs.
\end{itemize}

\section*{Example usage}

Here, we provide examples of how to use Molly.
We refer to the documentation for further details on how to use the package.
There are broadly two ways to set up a simulation.
The first is to explicitly define each part of the system.
For example, to simulate a Lennard-Jones fluid of 100 atoms with the velocity Verlet integrator and the Andersen \cite{Andersen1980} thermostat, and record the temperature throughout:
\begin{minted}[escapeinside=||,bgcolor=LightGray]{julia}
 using Molly

 n_atoms = 100
 boundary = CubicBoundary(2.0u"nm")
 temp = 298.0u"K"
 atom_mass = 10.0u"g/mol"

 atoms = [Atom(mass=atom_mass, σ=0.3u"nm", |\straightepsilon|=0.2u"kJ * mol^-1")
          for i in 1:n_atoms]
 coords = place_atoms(n_atoms, boundary; min_dist=0.3u"nm")
 velocities = [random_velocity(atom_mass, temp) for i in 1:n_atoms]
 pairwise_inters = (LennardJones(use_neighbors=false),)

 simulator = VelocityVerlet(
     dt=0.002u"ps",
     coupling=AndersenThermostat(temp, 1.0u"ps"),
 )

 sys = System(
     atoms=atoms,
     coords=coords,
     boundary=boundary,
     velocities=velocities,
     pairwise_inters=pairwise_inters,
     loggers=(temp=TemperatureLogger(100),),
 )

 simulate!(sys, simulator, 10_000)
\end{minted}

In practice, the starting structure and force field parameters are often read from input files.
For example, we can simulate a protein on the GPU with PME \cite{Darden1993}, Langevin dynamics and the Monte Carlo barostat \cite{Chow1995}:
\begin{minted}[escapeinside=||,bgcolor=LightGray]{julia}
 using Molly, CUDA

 T = Float32
 ff = MolecularForceField(
     joinpath(Molly.force_field_dir(), "amber14", "protein.ff14SB.xml"),
     joinpath(Molly.force_field_dir(), "amber14", "tip3p.xml"),
 )

 sys = System(
     joinpath(Molly.data_dir(), "crambin.pdb"),
     ff;
     array_type=CuArray,
     float_type=T,
     constraints=:hbonds,
     rigid_water=true,
     nonbonded_method=SetupPME(),
     hydrogen_mass=2,
     loggers=(
         energy=TotalEnergyLogger(10),
         writer=TrajectoryWriter(10, "traj_6mrr_20ps.dcd"),
     ),
 )

 minimizer = SteepestDescentMinimizer()
 simulate!(sys, minimizer)

 temp = T(298.0)u"K"
 random_velocities!(sys, temp)
 simulator = Langevin(
     dt=T(0.004)u"ps",
     temperature=temp,
     friction=T(1.0)u"ps^-1",
     coupling=MonteCarloBarostat(T(1.0)u"bar", temp, sys.boundary),
 )

 simulate!(sys, simulator, 5_000)
\end{minted}

This script is similar to the script used to generate the benchmarks presented later.
We can use a user-defined pairwise potential instead, which runs with similar performance if the potential has a similar amount of computation.
Following on from the last code block:
\begin{minted}[escapeinside=||,bgcolor=LightGray]{julia}
 using LinearAlgebra

 struct MyPairwiseInter{C, P} <: PairwiseInteraction
     cutoff::C
     param::P
 end

 function Molly.force(inter::MyPairwiseInter, vec_ij,
                      atom_i, atom_j, args...)
     r = norm(vec_ij)
     f = Molly.force_cutoff(inter.cutoff, inter, r, inter.param)
     fdr = f * vec_ij / r
     return fdr
 end

 function Molly.pairwise_force(::MyPairwiseInter, r, param)
     # Simple repulsion at short distance
     f = param * inv(r)
     return f
 end

 mypi = MyPairwiseInter(ShiftedPotentialCutoff(T(1.0)u"nm"), T(10.0)u"kJ/mol")
 # Replace the pairwise interactions in the system
 sys_mod = System(sys; pairwise_inters=(mypi,))

 # Calculate the new forces
 forces(sys_mod)
\end{minted}

The new potential can be used with any cutoff scheme.
Finally, we give an example of how to obtain gradients of the potential energy with respect to force field parameters.
This is useful for training force fields \cite{Thaler2021, BlancoGonzalez2026, Greener2024, Wang2014, Fuchs2025}.
\begin{minted}[escapeinside=||,bgcolor=LightGray]{julia}
 using Molly, Enzyme

 T = Float32
 ff = MolecularForceField(
     joinpath(Molly.force_field_dir(), "amber14", "protein.ff14SB.xml");
     units=false,
 )

 sys = System(
     joinpath(Molly.data_dir(), "crambin_nowater.pdb"),
     ff;
     units=false,
     float_type=T,
     grad_safe=true,
 )

 params_dic = extract_parameters(sys)  # A Dict from parameter name to value
 plan = ParameterPlan(sys, params_dic) # Link the parameter Dict to the system

 function loss(params_dic, plan, sys, coords)
     # Set up the system with the tracked parameters
     sys_params = inject_gradients(sys, params_dic, plan, coords)
     # Calculate some observable, here the potential energy
     return potential_energy(sys_params)
 end

 # Dict to hold parameter gradients
 grads_enzyme = Dict(k => zero(T) for k in keys(params_dic))

 # Calculate gradients with Enzyme
 autodiff(
     set_runtime_activity(Reverse),
     loss,
     Active,
     Duplicated(params_dic, grads_enzyme),
     Const(plan),
     Const(sys),
     Duplicated(copy(sys.coords), zero(sys.coords)),
 )

 grads_enzyme # Contains gradients
\end{minted}
If the system is on GPU, this will run on GPU as well.

\subsubsection*{Implementing new methods}

Finally, we show how Molly can be used to develop or implement algorithms, highlighting how easily functions can be added that are compatible with the rest of the package. We implemented the $\lambda$-dynamics with Bias-Updated Gibbs Sampling (LaDyBUGS) algorithm for relative binding free energy calculations \cite{Robo2023}. Free energy perturbation methods typically run a simulation for each edge of the alchemical network, whereas LaDyBUGS places all substituents in the same system and explores the fully connected network with one simulation.

Beyond the scripts implementing the algorithm itself, only three additions were needed to run LaDyBUGS in Molly: a multi-substituent hybrid system, and a lambda scheduler and long-range dispersion correction compatible with the multi-substituent system. All three implement Molly's own interfaces, so they slot into the simulation loop without any modification to the package.

\begin{figure}[H]
  \centering
  \includegraphics[width=0.6\textwidth]{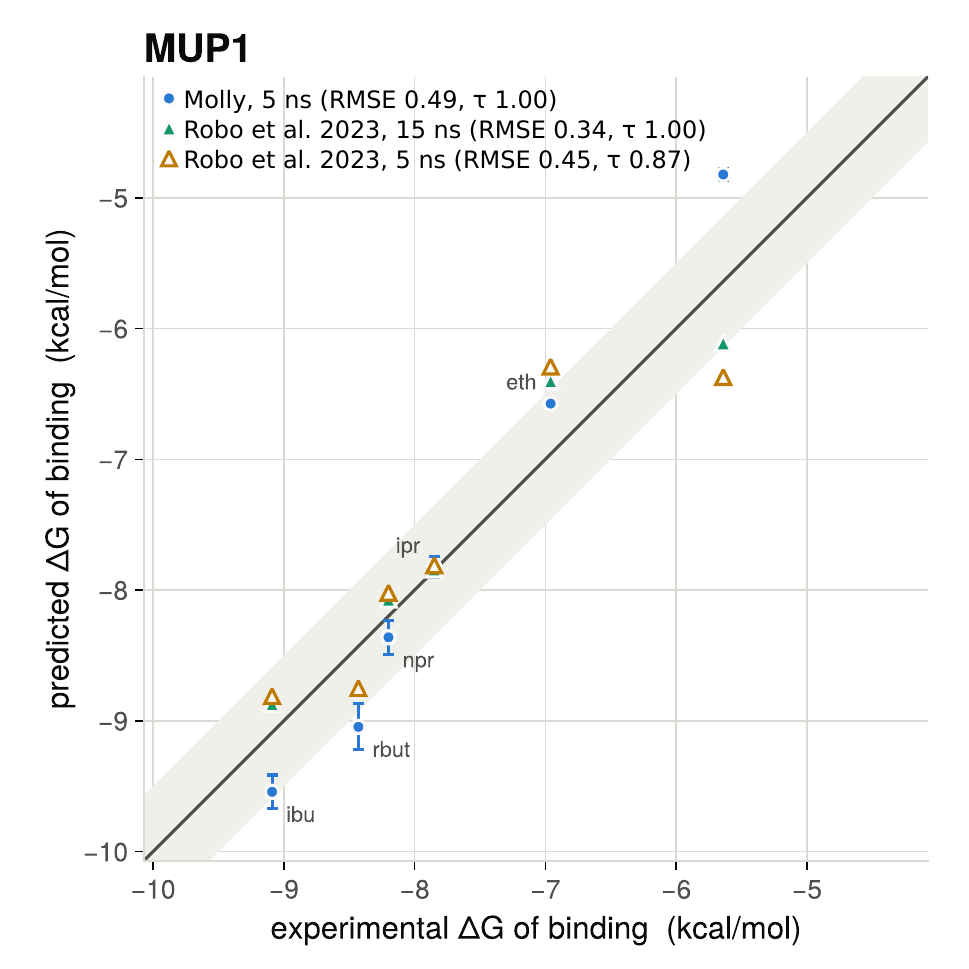}
  \caption{LaDyBUGS performance on the MUP1 test case from Robo et al.\ 2023 \cite{Robo2023}. LaDyBUGS is a relative binding free energy method that places all molecules in the pocket and runs one simulation to determine $\Delta G$ values. Three functions were added to model a multi-substituent system which easily integrated with the existing functions in Molly. The Molly values show the standard error of the mean.}
  \label{fig:ladybugs}
\end{figure}

In Figure~\ref{fig:ladybugs}, we show the results of a LaDyBUGS simulation for the MUP1 test case. The $\Delta G$ values obtained are close to those reported in Robo et al.\ 2023, with RMSE against experiment of 0.49/0.45 kcal/mol for Molly and that work respectively \cite{Robo2023}. The difference in $\Delta G$ values could be attributed to the different force fields used (AMBER ff14SB with GAFF for Molly \cite{Case2025}, CHARMM36m with CGenFF for the paper \cite{Huang2017}).

\section*{Correctness}

\begin{figure}[H]
  \centering
  \includegraphics[width=1.0\textwidth]{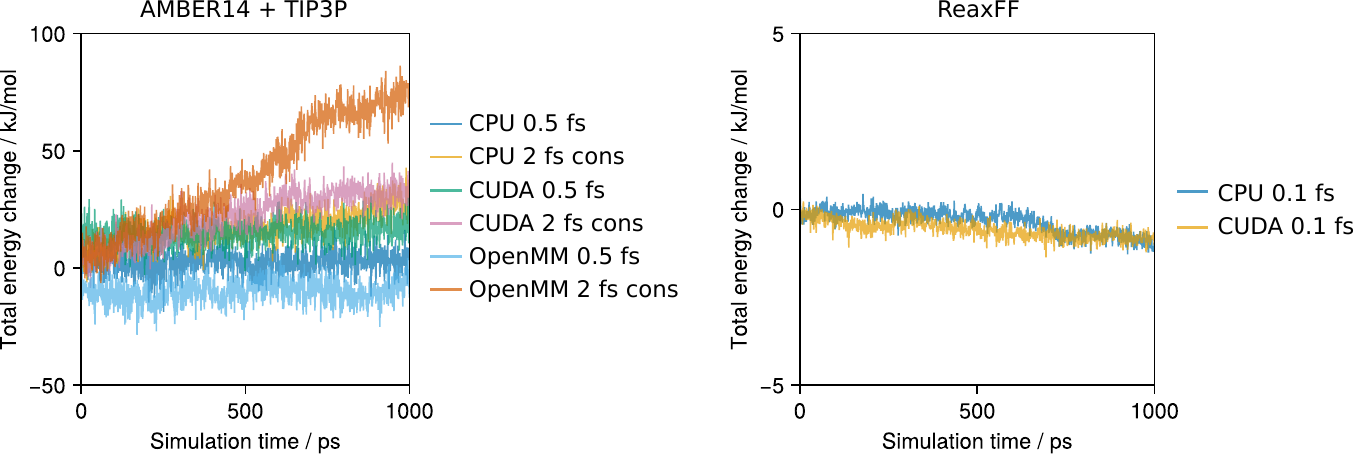}
  \caption{Energy conservation in Molly. The test system is the solvated crambin protein (13,191 atoms). The AMBER14 \cite{Case2025} force field and TIP3P water was used with PME for electrostatics. The non-bonded cutoff was 1 nm with a polynomial cutoff switching on at 0.9 nm for Lennard-Jones interactions. For the ReaxFF simulation the parameters from Monti et al.\ 2013 \cite{Monti2013} and a smoothness correction \cite{Furman2019, Furman2020} were used. In both cases, double precision was used on both platforms. A 10 ps equilibration in the NVT ensemble at 300 K with the Langevin integrator was followed by a 1 ps simulation in the NVE ensemble with the velocity Verlet integrator and the stated time step. ``Cons'' indicates that bonds to hydrogen were constrained and water was rigid. The total energy is logged every 1 ps and plotted as a difference from the starting total energy.}
  \label{fig:conservation}
\end{figure}

It is easy to make silent errors when implementing MD algorithms.
We have developed extensive tests for Molly and compare calculated properties to OpenMM or experimental values where possible.
Gradients from AD are tested against those computed by finite differences.
Table~\ref{tab:correctness} shows that the potential energy and forces calculated by Molly match OpenMM for a typical solvated protein system.
Figure~\ref{fig:conservation} shows the total energy of the same system over a 1 ns simulation in the NVE ensemble using AMBER14 \cite{Case2025} or the ReaxFF force field \cite{vanDuin2001, Chenoweth2008}.
The total energy ends up less than $4 \times 10^{-3}$ kJ/mol per atom different to the starting point in all cases.

\begin{table}[H]
  \centering
  \begin{footnotesize}
    \begin{tabular}{ l c c c c c c c c }
\toprule
Force field            & \multicolumn{2}{c}{CPU f64} & \multicolumn{2}{c}{CPU f32} & \multicolumn{2}{c}{CUDA f64} & \multicolumn{2}{c}{CUDA f32} \\
\cmidrule(lr){2-3}
\cmidrule(lr){4-5}
\cmidrule(lr){6-7}
\cmidrule(lr){8-9}
                       & Δ PE     & Δ force          & Δ PE     & Δ force          & Δ PE     & Δ force           & Δ PE     & Δ force           \\
\midrule
AMBER14 reaction field & 5.40e-06 & 2.53e-08 & 1.37e-02 & 8.01e-02 & 5.40e-06 & 2.53e-08 & 3.23e-02 & 8.00e-02 \\
AMBER14 PME            & 1.89e-01 & 4.20e-02 & 1.93e-01 & 9.52e-02 & 1.89e-01 & 4.20e-02 & 2.45e-01 & 9.51e-02 \\
AMBER14 PME cons       & 1.89e-01 & 4.20e-02 & 1.92e-01 & 4.37e-02 & 1.89e-01 & 4.20e-02 & 2.44e-01 & 4.36e-02 \\
AMBER14 OBC2           & 2.45e-04 & 1.88e-05 & 2.47e-03 & 7.81e-01 & 2.45e-04 & 1.88e-05 & 1.06e-02 & 7.81e-01 \\
AMBER14 GBNeck2        & 2.80e-04 & 1.81e-05 & 2.80e-03 & 7.81e-01 & 2.80e-04 & 1.81e-05 & 4.99e-03 & 7.81e-01 \\
CHARMM36 PME           & 1.87e-01 & 4.20e-02 & 1.62e-01 & 8.05e-02 & 1.87e-01 & 4.20e-02 & 2.17e-01 & 8.05e-02 \\
\bottomrule
    \end{tabular}
  \end{footnotesize}
  \caption{Comparing potential energy and forces to OpenMM \cite{Eastman2024, Eastman2017}. The OpenMM reference platform was used. The Molly values were calculated on CPU (32 threads) or CUDA GPU with double precision (f64) or single precision with double precision accumulation (f32). Δ~PE is the difference between the Molly and OpenMM potential energy in kJ/mol. Δ~force is the mean magnitude of the vector difference between the Molly and OpenMM force on each atom in kJ mol\textsuperscript{-1} nm\textsuperscript{-1}. The test system is the solvated crambin protein (13,191 atoms). The AMBER14 \cite{Case2025} force field and TIP3P water was used with either the reaction field approximation or PME. CHARMM36 refers to the CHARMM36 force field with its corresponding water model \cite{Best2012}. The non-bonded cutoff was 1 nm. ``Cons'' refers to the case where bonds to hydrogen are constrained and water was rigid during integration, so constrained bonds and angles do not contribute to the potential energy or forces. For the OBC2 \cite{Onufriev2004} and GBNeck2 \cite{Nguyen2013} GBSA implicit solvent models, crambin without solvent was used (642 atoms) with no non-bonded cutoff and a Debye-Huckel screening parameter \cite{Srinivasan1999} of 1 nm\textsuperscript{-1}.}
  \label{tab:correctness}
\end{table}

\section*{Performance}

\begin{figure}[H]
  \centering
  \includegraphics[width=0.8\textwidth]{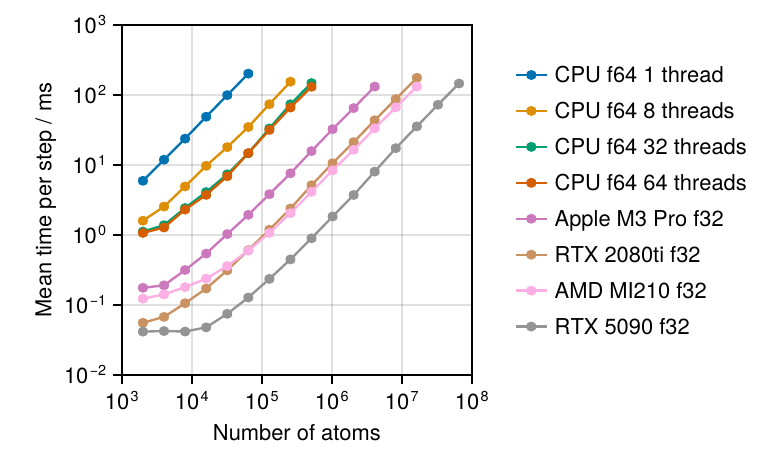}
  \caption{Performance scaling in Molly. Systems of a given number of atoms were generated by placing the atoms randomly in a cubic box with a side length chosen to give the atomic density of water. The only interaction was the Lennard-Jones potential with \textsigma\ = 0.1 nm, \straightepsilon\ = 1.0 kJ/mol and a cutoff at 1 nm. An energy minimisation was followed by simulation using the velocity Verlet integrator with a 1 fs time step. CPU runs used an AMD EPYC 9654; GPU runs used a single GPU.}
  \label{fig:scaling}
\end{figure}

Performance is critical in MD software since properties of interest occur much slower than the simulation time step.
The scaling of run time with atom number is shown in Figure~\ref{fig:scaling} for a Lennard-Jones fluid and indicates linear scaling above 20,000 atoms on the GPU.
Over 100 million atoms can run on a modern GPU, with 16 million atoms taking 36 ms/step.
The performance of MD simulations with various settings on two biomolecular systems is shown in Table~\ref{tab:performance}.
In general, performance is similar to OpenMM on both GPU and CPU, reaching 0.9 \textmu s per day of simulation for the larger system with conventional NPT simulation settings on a modern GPU.
Molly is not optimised for maximal use of single instruction, multiple data (SIMD) primitives on CPU.
Performance in Molly has improved considerably in recent releases and will continue to be improved.

\begin{table}[H]
  \centering
  \begin{scriptsize}
    \begin{tabular}{ l r r r r r r r r }
\toprule
\textbf{Crambin - 13,191 atoms}  & \multicolumn{2}{c}{RTX 5090} & \multicolumn{2}{c}{RTX 2080ti} & \multicolumn{2}{c}{CPU 32 threads} & AMD MI210 & Apple M3 Pro \\
\cmidrule(lr){2-3}
\cmidrule(lr){4-5}
\cmidrule(lr){6-7}
\cmidrule(lr){8-8}
\cmidrule(lr){9-9}
Method                           & Molly  & OpenMM              & Molly   & OpenMM               & Molly     & OpenMM                 & Molly     & Molly        \\
\midrule
Velocity Verlet                  & 0.065  & 0.063               & 0.16    & 0.15                 &  2.6      & 3.8                    & 0.22      & 0.58         \\
Langevin                         & 0.063  & 0.065               & 0.16    & 0.15                 &  2.7      & 3.2                    & 0.22      & 0.58         \\
Langevin cons                    & 0.088  & 0.071               & 0.18    & 0.15                 &  9.1      & 3.3                    & 0.30      & 0.62         \\
Langevin cons PME                & 0.15   & 0.084               & 0.25    & 0.20                 &   12      & 6.1                    & 0.48      & 0.97         \\
Langevin cons PME MC baro        & 0.16   & 0.11                & 0.29    & 0.23                 &   13      & 6.3                    & 0.52      & 1.0          \\
Langevin cons PME CR baro        & 0.16   & -                   & 0.28    & -                    &   12      & -                      & 0.51      & 1.0          \\
Langevin cons OBC2               & 0.12   & 0.070               & 0.16    & 0.11                 &  7.4      & 6.8                    & 0.41      & 0.54         \\
Langevin cons GBNeck2            & 0.14   & 0.082               & 0.19    & 0.12                 &  7.5      & 5.1                    & 0.48      & 0.58         \\
\midrule
\textbf{ApoA1 - 92,224 atoms}    & \multicolumn{2}{c}{RTX 5090} & \multicolumn{2}{c}{RTX 2080ti} & \multicolumn{2}{c}{CPU 32 threads} & AMD MI210 & Apple M3 Pro \\
\cmidrule(lr){2-3}
\cmidrule(lr){4-5}
\cmidrule(lr){6-7}
\cmidrule(lr){8-8}
\cmidrule(lr){9-9}
Method                           & Molly  & OpenMM              & Molly   & OpenMM               & Molly     & OpenMM                  & Molly    & Molly        \\
\midrule
Velocity Verlet                  & 0.22   & 0.18                &  1.1    & 0.59                 & 19        & 26                      &  0.93    &   3.7        \\
Langevin                         & 0.22   & 0.18                &  1.1    & 0.61                 & 19        & 20                      &  0.92    &   3.7        \\
Langevin cons                    & 0.23   & 0.18                &  1.1    & 0.62                 & 26        & 21                      &  1.0     &   3.9        \\
Langevin cons PME                & 0.34   & 0.24                &  1.6    & 0.88                 & 49        & 28                      &  1.6     &   6.1        \\
Langevin cons PME MC baro        & 0.37   & 0.35                &  1.7    & 1.0                  & 52        & 30                      &  1.7     &   6.3        \\
Langevin cons PME CR baro        & 0.36   & -                   &  1.6    & -                    & 51        & -                       &  1.7     &   6.1        \\
Langevin cons OBC2               & 4.4    & 0.69                &   19    & 2.7                  & 810       & 41                      &   25     &    97        \\
Langevin cons GBNeck2            & 4.9    & 0.83                &   21    & 3.4                  & 1400      & 49                      &   27     &   100        \\
\bottomrule
    \end{tabular}
  \end{scriptsize}
  \caption{The performance of Molly on biomolecules in ms/step. Various simulation settings are benchmarked on two solvated biomolecules. Langevin refers to the middle discretisation \cite{Zhang2019}. The SETTLE \cite{Miyamoto1992} and LINCS \cite{Hess1997} algorithms are used for constraints, with bonds to hydrogen and all water molecules constrained. The reaction field approximation is used except where PME is noted. A 1 nm non-bonded cutoff is used. When relevant, the temperature is 300 K and the pressure is 1 bar. The barostats used are either the Monte Carlo barostat \cite{Chow1995, Aqvist2004} (MC), which does not require virial computation, or the C-rescale barostat \cite{Bernetti2020} (CR), which does. The OpenMM CUDA platform was used, except for CPU where the CPU platform was used. For the OBC2 \cite{Onufriev2004} and GBNeck2 \cite{Nguyen2013} GBSA implicit solvent models, structures without solvent were used (642 atoms for crambin and 27,850 atoms for ApoA1) with a 2 nm non-bonded cutoff and a Debye-Huckel screening parameter \cite{Srinivasan1999} of 1 nm\textsuperscript{-1}. All numbers are given to two significant figures. 1 ms/step corresponds to 346 ns/day with a 4 fs time step. CPU runs used 32 threads on an AMD EPYC 9654. GPU runs used a single GPU.}
  \label{tab:performance}
\end{table}

ReaxFF simulation performance is compared with the publicly available ReaxFF codes LAMMPS \cite{Thompson2022}, PuReMD \cite{Aktulga2012} and JAX MD \cite{Schoenholz2019} on the same two biomolecular systems (Table \ref{tab:reaxff-speed}). Molly achieved the lowest CPU and GPU runtimes among the implementations tested. Relative to LAMMPS, GPU speedups were 3.5-fold for crambin and 2.6-fold for ApoA1. The corresponding CPU runtimes were 38\% and 31\% lower, respectively.

\begin{table}[H]
  \centering
  \begin{small}
  \begin{tabular}{lrrrr}
  \toprule
  Implementation
  & \multicolumn{2}{c}{Crambin}
  & \multicolumn{2}{c}{ApoA1} \\
  \cmidrule(lr){2-3}
  \cmidrule(lr){4-5}
  & CPU & GPU & CPU & GPU \\
  \midrule
  Molly                        & 21.3  & 3.9  & 164.9  & 22.8  \\
  LAMMPS \cite{Thompson2022}   & 34.2  & 13.7 & 240.3  & 59.6  \\
  PuReMD \cite{Aktulga2012}    & 125.1 & 38.2 & 826.4  & 221.9 \\
  JAX MD \cite{Schoenholz2019} & 669.4 & 25.1 & 8665.0 & 198.0 \\
  \bottomrule
  \end{tabular}
  \end{small}
  \caption{ReaxFF simulation performance. The systems are solvated crambin (13,191 atoms) and solvated ApoA1 (92,224 atoms). Values are median wall-clock times in ms per MD step across three runs. All simulations used the Monti et al.\ 2013 ProtReaxFF force field \cite{Monti2013}, double precision, a 0.25~fs time step, and a Nos\'e--Hoover thermostat with a target temperature of 300~K. Charge equilibration was performed every step with a requested tolerance of $10^{-6}$. CPU runs used 32 threads on an AMD Ryzen Threadripper PRO 9975WX; GPU runs used one NVIDIA GeForce RTX 5090. LAMMPS (Feature release 13 November 2026) used Kokkos/OpenMP on CPU and Kokkos/CUDA on GPU. PuReMD (development commit \texttt{7276c15}) used OpenMP on CPU and MPI+CUDA on GPU. JAX MD (version 0.2.29) used JAX 0.12.0.1 on CPU and 0.11.1 on GPU; the older GPU version was selected because 0.12.0.1 exhibited a GPU performance regression.}
  \label{tab:reaxff-speed}
\end{table}

Performance when calculating gradients is also important.
For example, the gradient of the potential energy with respect to all 3,005 force field parameters of the solvated crambin system can be calculated.
This takes 37 ms on CPU or 12 ms on GPU after compilation, which is 12x or 5x times slower respectively than the isolated potential energy call.
Since reverse mode AD is used, the run time is independent of the number of parameters.
This is fast enough to train force fields efficiently using ensemble gradient techniques \cite{Wang2014, Thaler2021} without the gradient calculation being the limiting step.
The slow compilation cost is only paid once.

\section*{Discussion}

We have generally found Julia to be an effective language for writing a MD package.
It is possible to achieve good performance with fairly readable code in a reasonable time, though low-level optimisation is required for performance-critical cases such as the pairwise force kernels on GPU.
One challenge has been making use of SIMD primitives on CPU \cite{Pall2013}, and we have not yet applied this in the generic way that would allow it to be used on the CPU path to reach the high performance of GROMACS \cite{Abraham2015, Pall2020}.
We also do not take account of non-uniform memory access.

Whilst we benchmark up to millions of atoms here, larger simulations are run in software like GROMACS \cite{Abraham2015, Pall2020} and LAMMPS \cite{Thompson2022} by making use of domain decomposition algorithms. Future versions of Molly may implement these methods and allow single simulations to be run on multiple GPUs.

MD methods have been continuously developed for decades, and this is likely to continue.
The recent rise of MLIPs has broadened the range of functional forms for simulation \cite{Wang2025}, which spans from DFT to molecular mechanics to coarse-grained models.
Flexible and performant simulation packages like Molly will be important both for developing new approaches and for making them available to users.

\subsection*{Availability}

Molly is available under a permissive licence at \url{https://github.com/JuliaMolSim/Molly.jl}.
Scripts to reproduce the results are available in the repository.

\subsection*{Conflict of interest}

The authors declare no competing interests.

\subsection*{Acknowledgements}

We thank Jake Grimmett, Toby Darling and Ivan Clayson for help with high-performance computing.
We thank the Julia developers and community for their support.
This work was supported by the Medical Research Council, as part of United Kingdom Research and Innovation (also known as UK Research and Innovation) [MC\_UP\_1201/33].
For the purpose of open access, the MRC Laboratory of Molecular Biology has applied a CC BY public copyright licence to any Author Accepted Manuscript version arising.

\begin{footnotesize}
\bibliographystyle{achemso}
\bibliography{library}
\end{footnotesize}

\end{document}